\ifdefined\pdfminorversion\pdfminorversion=7\relax\fi
\documentclass[aps,prd,twocolumn,superscriptaddress,nofootinbib,floatfix]{revtex4-2}

\usepackage{amsmath,amssymb,bm}
\usepackage{graphicx}
\usepackage{booktabs}
\usepackage[colorlinks=true,allcolors=blue]{hyperref}
\hypersetup{pdftitle={Learning Wave-Optics Gravitational Lensing from the Geometry of Axisymmetric Lenses},pdfauthor={Yan Liu, Tianyu Zhao, Ziren Luo, Peng Xu}}

\begin{document}

\title{Learning Wave-Optics Gravitational Lensing\texorpdfstring{\\}{ }%
from the Geometry of Axisymmetric Lenses}

\author{Yan Liu}
\affiliation{School of Fundamental Physics and Mathematical Sciences, Hangzhou Institute for Advanced Study, University of Chinese Academy of Sciences, Hangzhou 310024, China}
\affiliation{Institute of Mechanics, Chinese Academy of Sciences, Beijing 100190, China}
\affiliation{University of Chinese Academy of Sciences, Beijing 100049, China}
\affiliation{National Time Service Center, Chinese Academy of Sciences, Xi'an 710600, China}

\author{Tianyu Zhao}
\thanks{\texttt{tyzhao@bnu.edu.cn}, \texttt{xupeng@imech.ac.cn}}
\affiliation{Shanghai Smart Logic Technology Co., Ltd., Shanghai 200443, China}

\author{Ziren Luo}
\affiliation{School of Fundamental Physics and Mathematical Sciences, Hangzhou Institute for Advanced Study, University of Chinese Academy of Sciences, Hangzhou 310024, China}
\affiliation{Center for Gravitational Wave Experiment, National Microgravity Laboratory, Institute of Mechanics, Chinese Academy of Sciences, Beijing 100190, China}
\affiliation{Taiji Laboratory for Gravitational Wave Universe (Beijing/Hangzhou), University of Chinese Academy of Sciences, Beijing 100049, China}

\author{Peng Xu}
\thanks{\texttt{tyzhao@bnu.edu.cn}, \texttt{xupeng@imech.ac.cn}}
\affiliation{School of Fundamental Physics and Mathematical Sciences, Hangzhou Institute for Advanced Study, University of Chinese Academy of Sciences, Hangzhou 310024, China}
\affiliation{Center for Gravitational Wave Experiment, National Microgravity Laboratory, Institute of Mechanics, Chinese Academy of Sciences, Beijing 100190, China}
\affiliation{Taiji Laboratory for Gravitational Wave Universe (Beijing/Hangzhou), University of Chinese Academy of Sciences, Beijing 100049, China}

\begin{abstract}
Gravitational lensing imprints frequency-dependent diffraction and interference on gravitational waves, encoding the mass and internal structure of intervening lenses.
Evaluating these modulations across broad frequency bands demands repeated computation of oscillatory diffraction integrals that slow inference.
We introduce the Surrogate Wave-optics Envelope Lensing Library (\textsc{SWELL}), which uses image delays derived from the Fermat potential to encode fringe phases in network inputs or to construct explicit phase carriers for learned complex envelopes.
Caustic scaling and topology-dependent readouts extend this approach across five axisymmetric lens profiles with distinct internal scales and image multiplicities.
For a fiducial equal-mass binary with a redshifted lens-mass-to-binary-total-mass ratio $\mathcal R_M\equiv M_{L,z}/M_{\rm tot}=500$, the 95th-percentile Laser Interferometer Space Antenna (LISA) waveform mismatch spans $5.35\times10^{-7}$ to $8.35\times10^{-4}$, rising near the cored isothermal radial fold where geometrical optics also deteriorates.
Batched GPU evaluations run $85.8\times$ to $388\times$ faster than four-worker \textsc{GLoW} integration, enabling rapid wave-optics modeling for space-based detectors.
\end{abstract}

\maketitle

\section{Introduction}
\label{sec:intro}

As two black holes spiral together, the gravitational waves they emit sweep upward in frequency~\cite{Abbott2016}. An intervening lens imprints frequency-dependent diffraction and interference on the observed waveform~\cite{Nakamura1999,Takahashi2003,Oguri2019,Grespan2023,Meena2020}. In the geometric limit, isolated images arrive with distinct delays and Morse phase shifts~\cite{Dai2017}, producing fringes spaced inversely with the relative time delay. Once the wave period approaches that delay, finite-frequency diffraction alters the modulation in a manner sensitive to the projected mass distribution~\cite{Caliskan2023b,Tambalo2023}. Millihertz signals detected by LISA~\cite{AmaroSeoane2017,Colpi2024}, Taiji~\cite{Hu2017,Ruan2020,Ren2023,Du2026}, and TianQin~\cite{Luo2016} can probe these structures, provided waveforms can be evaluated rapidly across source positions and lens parameters~\cite{Caliskan2023a,Yuan2026}.

Modeling lensed gravitational waveforms reduces to evaluating a source-independent complex amplification factor through the thin-lens diffraction integral~\cite{Nakamura1999,Takahashi2003}. For a point mass, the integral reduces to a closed form involving a confluent hypergeometric function~\cite{Takahashi2003}, and analytic series are available for the singular isothermal sphere~\cite{Matsunaga2006}. For the cored, truncated, and dark-matter halo profiles considered here, the reference solutions require numerical integration. High-frequency asymptotic expansions, including geometrical and quasi-geometrical optics~\cite{Takahashi2004}, fail in the diffraction regime and diverge at caustics~\cite{Berry1980}, whereas direct numerical quadrature confronts severe phase cancellation from rapidly oscillating integrands over unbounded domains. Modern solvers address these oscillations through equal-arrival-time contour integration in the time domain~\cite{Ulmer1995,Tambalo2023,VillarrubiaRojo2025}, Picard--Lefschetz contour deformation~\cite{Feldbrugge2023}, or interpolation over precomputed tables~\cite{Wright2022}. Nevertheless, per-configuration numerical integration remains costly for dense Bayesian sampling across multiparameter lens families, while fixed-grid tables grow large and susceptible to aliasing as interference fringes tighten at high frequency.

\begin{figure*}[t]
\centering
\includegraphics[width=\textwidth]{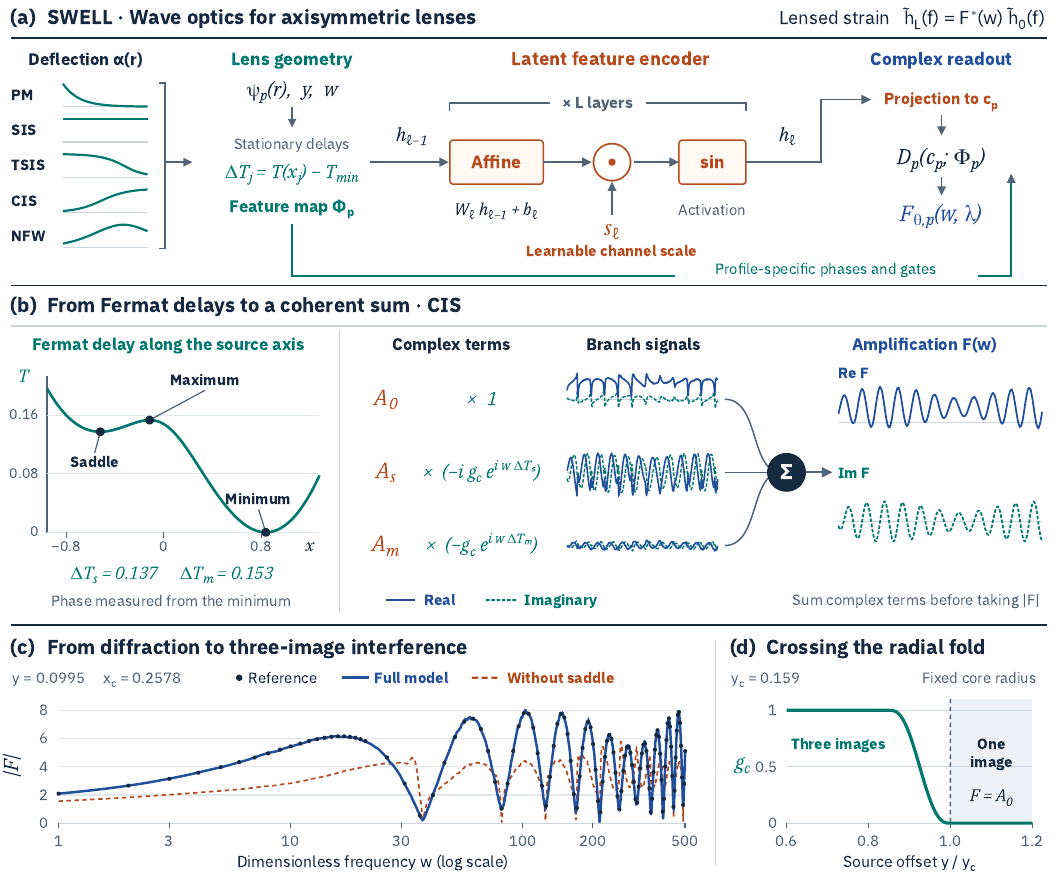}
\caption{From lens geometry to the lensed waveform. (a) Deflection curves are normalized separately over $0.03\le r\le6$ ($x_b=1.28$ for TSIS and $x_c=0.2578$ for CIS). The encoder shows the learned channel scales and omits fixed frequency factors. (b) The CIS stationary points set the phases of three complex terms that sum to $F$ over $1\le w\le501$ on a linear scale. (c) Removing the saddle at fixed encoder outputs reduces fringe contrast. Dots show numerical solutions of Eq.~\eqref{eq:hankel}. (d) Only $A_0$ contributes beyond the radial fold.}
\label{fig:arch}
\end{figure*}

Deep networks have already lowered analogous computational barriers across gravitational-wave analysis. Convolutional classifiers match matched-filter sensitivity in simulated Gaussian noise~\cite{Gabbard2018}, while neural posterior estimators amortize source inference~\cite{Dax2021} and extend to point-mass microlensing~\cite{Caldarola2026}. On the waveform side, neural surrogates accelerate aligned-spin and precessing binary signals~\cite{Khan2021,Thomas2022}. Because a fixed lens multiplies every binary waveform by the same amplification factor, learning that factor directly decouples lensing evaluation from binary modeling.

Previous wave-optics surrogates have focused primarily on point-mass (PM) and singular isothermal sphere (SIS) lenses. Deka \textit{et al.}~\cite{Deka2025} used Gaussian processes to interpolate regularized time-domain responses for these profiles. Zhang \textit{et al.}~\cite{Zhang2026} trained sinusoidal networks directly in the frequency domain. Varying the core radius of a cored isothermal sphere (CIS), for instance, shifts a radial caustic across the source position and alters the number of geometric images. Two stationary points coalesce and vanish on the shadow side, yet diffraction oscillations persist outside the geometric boundary.

To address both rapid high-frequency oscillations and changing image multiplicity, we introduce the Surrogate Wave-optics Envelope Lensing Library (\textsc{SWELL}) for five axisymmetric lens profiles: PM, SIS, truncated singular isothermal sphere (TSIS), CIS, and Navarro--Frenk--White (NFW) halos. First, we test how much rapid spectral variation follows directly from lens geometry by comparing PM networks with and without geometric phase inputs and by removing the saddle-point term from the CIS readout at fixed coefficients. Second, we handle changes in image count across radial folds through two distinct readouts: CIS suppresses the merging pair with a smooth gate, whereas NFW continues both secondary phases beyond the caustic, with separately trained weights for each profile. Third, we separate spectral errors, detector-weighted waveform mismatches, and evaluation times across configurations, lens-to-source mass ratios, and batch sizes, comparing against geometrical optics (GO) and \textsc{GLoW}.

Section~\ref{sec:theory} connects axisymmetric Fermat geometry to the \textsc{SWELL} architecture, training protocol, and waveform metrics. Section~\ref{sec:results} evaluates reconstructed amplification factors, time-domain waveforms, image-boundary accuracy, mass scaling, and computational cost. Section~\ref{sec:discussion} synthesizes the operational role of image delays, caustic treatment, and detector weighting.

\section{Method}
\label{sec:theory}

\subsection{Wave optics of gravitational lensing}
\label{sec:diffraction}

\paragraph{Diffraction integral and geometrical optics.}
In the thin-lens approximation, the frequency-dependent response depends on the arrival-time surface across the lens plane~\cite{Nakamura1999,Takahashi2003,VillarrubiaRojo2025}. Letting $\bm x$ and $\bm y$ denote dimensionless coordinates in the lens and source planes, the dimensionless Fermat delay reads
\begin{equation}
T(\bm{x},\bm{y}) = \frac{1}{2}|\bm{x}-\bm{y}|^2 - \psi(\bm{x}) - T_{\min},
\label{eq:fermat}
\end{equation}
\begin{table*}[t]
\caption{Image topology and its role in the feature map $\Phi_p$ and readout $D_p$. Arrows follow increasing source offset $y$. The CIS fold requires $0<x_c<1/2$. The phase factors $E_j=\exp(iw\Delta T_j)$ use continued secondary delays beyond the NFW fold. The delay at the lens center is $\Delta T_{\rm origin}$.}
\label{tab:profiles}
\centering\small
\setlength{\tabcolsep}{5pt}
\renewcommand{\arraystretch}{1.23}
\begin{ruledtabular}
\begin{tabular}{llll}
Lens & Image topology & Selected inputs to $\Phi_p$ & Readout $D_p$ \\
\hline
PM & $2$ & $\log_{10}(yw),\ \sin(w\Delta T),\ \cos(w\Delta T)$ & Polar amplitude and phase \\
SIS & $2\to1$ at $y=1$ & $y,\ \log_{10}w,\ wy$ & $D+g(A_0+A_1e^{2iyw}-D)$ \\
TSIS & $2\to1$ at $y=1$ & $x_b,\ \log_{10}(wx_b)$ & $A_0+gA_sE_s$ \\
CIS & $3\to1$ at $y=y_c$ & $x_c,\ \log_{10}(wx_c),\ \zeta$ & $A_0+g_c(-iA_sE_s-A_mE_m)$ \\
NFW & $3\to1$ at $y=y_c$ & $\psi_0,\ wy_c,\ w\Delta T_{\mathrm{origin}},\ wyx_+$ & $B(A_0+A_sE_s+A_mE_m)$ \\
\end{tabular}
\end{ruledtabular}
\end{table*}
where $\psi$ is the deflection potential and $T_{\min}$ sets the earliest arrival to zero. Axisymmetry reduces the source position to its radial offset $y=|\bm y|$, and the lens configuration $\bm\lambda$ collects $y$ together with any internal structure parameter. Integrating over the azimuth of $\bm x$ yields the complex amplification factor at dimensionless frequency $w$,
\begin{align}
F(w,\bm{\lambda}) &= -i w e^{i w (\frac{1}{2}y^2 - T_{\min})} \nonumber\\
&\quad \times \int_0^\infty dx\, x\, J_0(w x y) \exp\!\left[i w \left(\frac{1}{2}x^2 - \psi(x)\right)\right],
\label{eq:hankel}
\end{align}
where $x=|\bm x|$ and $J_0$ is the zeroth-order Bessel function. For lens redshift $z_L$ and critical surface density $\Sigma_{\rm cr}$, the chosen lens-plane length unit $\xi_0$ defines an effective redshifted mass $M_{L,z}=(1+z_L)\pi\Sigma_{\rm cr}\xi_0^2$~\cite{VillarrubiaRojo2025}. We set $\xi_0$ to the Einstein radius for PM, the parent SIS Einstein radius $r_E$ for all three isothermal models, and the scale radius $r_s$ for NFW.

At high frequency, phase cancellation concentrates Eq.~\eqref{eq:hankel} near stationary points of $T$. Isolated, nondegenerate images yield the geometrical-optics (GO) sum
\begin{equation}
F_{\mathrm{GO}}(w,\bm{\lambda}) = \sum_j |\mu_j|^{1/2} \exp\!\left(i w T_j - \frac{i\pi}{2} m_j\right),
\label{eq:fgo}
\end{equation}
with image delay $T_j=T(\bm x_j,\bm y)$, signed magnification $\mu_j=[\det\nabla^2 T(\bm x_j,\bm y)]^{-1}$, and Morse index $m_j$ equal to the number of negative Hessian eigenvalues. A minimum, saddle, and maximum carry the factors $1$, $-i$, and $-1$, respectively. Any pair separated by $\Delta T_{jk}\neq 0$ produces interference fringes spaced by $\Delta w_{\rm fr}=2\pi/|\Delta T_{jk}|$, a frequency scale determined entirely by the potential even when GO amplitudes fail.

\paragraph{Image topology and caustic scaling.}
For $y>0$, images opposite the source satisfy $y=\alpha(x)-x$, where $\alpha=\partial_x\psi$ is the radial deflection. The image count changes when this branch reaches an endpoint or attains a local maximum at a radial fold $x_r>0$ with $\alpha'(x_r)=1$. We denote either upper boundary by $y_b$, writing $y_b=y_c$ at a fold.

The point-mass potential $\psi_{\rm PM}(x)=\ln x$ admits two images for all $y>0$, separated by
\begin{equation}
\Delta T_{\mathrm{PM}}(y) = \frac{1}{2} y \sqrt{y^2 + 4} + \ln\!\left(\frac{\sqrt{y^2+4}+y}{\sqrt{y^2+4}-y}\right).
\label{eq:dt_pm}
\end{equation}
For the singular isothermal sphere, $\psi_{\rm SIS}(x)=x$ gives unit deflection, placing the pseudo-caustic at $y_b=1$ where the saddle hits the origin; inside, the delay is $2y$ and the fringe spacing is $\pi/y$. The truncated singular isothermal sphere (TSIS) adopts $\kappa_{\rm TSIS}=\operatorname{erfc}(x/x_b)/(2x)$ with $x_b=r_b/r_E$ in the \textsc{GLoW} convention~\cite{VillarrubiaRojo2025}. Outer truncation alters the delay and fringe spacing, yet leaves $\alpha(0^+)=1$ and keeps the pseudo-caustic fixed at $y_b=1$~\cite{Evans1998}.

A finite core changes the image multiplicity altogether. With core radius $x_c=r_c/r_E$, the cored isothermal sphere (CIS) obeys
\begin{align}
\psi_{\mathrm{CIS}}(x; x_c) &= \sqrt{x^2 + x_c^2} - x_c + x_c \ln\!\left(\frac{2 x_c}{\sqrt{x^2+x_c^2}+x_c}\right), \nonumber\\
\alpha_{\mathrm{CIS}}(x; x_c) &= \frac{x}{\sqrt{x^2+x_c^2}+x_c}.
\label{eq:cis_pot}
\end{align}
Its central convergence is $1/(2x_c)$, so only one image exists when $x_c\ge 1/2$. For $0<x_c<1/2$, the radial critical condition yields $s_r=(\sqrt{x_c^2+4x_c}-x_c)/2$ and $x_r=\sqrt{s_r^2-x_c^2}$, fixing the fold radius at
\begin{equation}
y_c(x_c) = \frac{x_r}{s_r + x_c} - x_r.
\label{eq:yc_cis}
\end{equation}
\begin{table*}[t]
\caption{Training domains and network sizes. Fit and Val.\ count distinct lens geometries. Each node represents one frequency per training geometry. The two $\omega$ values apply to the first and subsequent layers, respectively. Parameter counts are in millions.}
\label{tab:specs}
\centering\footnotesize
\setlength{\tabcolsep}{3.5pt}
\renewcommand{\arraystretch}{1.16}
\begin{ruledtabular}
\begin{tabular}{lrrrllllcr}
 & \multicolumn{3}{c}{Training data} & \multicolumn{3}{c}{Physical domain} & \multicolumn{3}{c}{Network}\\
\cline{2-4}\cline{5-7}\cline{8-10}
Lens & Fit & Val. & Nodes & $y$ & Structure & $w$ & Hidden layers & $\omega_1/\omega_{>1}$ & Parameters (M)\\
\hline
PM & 194424 & 512 & 200 & $[0.01,10]$ & --- & $[10^{-4},10^4]$ & $4\times512$ & 150/30 & 0.795\\
SIS & 44306 & 512 & 2000 & $[0.001,5]$ & --- & $[10^{-2},10^3]$ & $2(4\times256)+3\times128$ & 30/30 & 0.633\\
TSIS & 90000 & 5000 & 1000 & $[0.05,10]$ & $x_b\in[0.1,5]$ & $[10^{-2},10^3]$ & $4\times512$ & 100/30 & 0.796\\
CIS & 90000 & 5000 & 1000 & $[0.01,10]$ & $x_c\in[0.05,3]$ & $[10^{-2},10^3]$ & $4\times512$ & 30/30 & 0.798\\
NFW & 16384 & 1024 & 800 & $[0.001,10]$ & $\psi_0\in[0.05,3]$ & $[0.124,10^3]$ & $5\times256$ & --- & 0.268\\
\end{tabular}
\end{ruledtabular}
\end{table*}
At $y=y_c$ the saddle and maximum coalesce, leaving a single primary image for $y>y_c$.

Although the Navarro--Frenk--White (NFW) density diverges logarithmically at the center, its deflection vanishes there as well~\cite{Navarro1997,Bartelmann1996}. In units of $r_s$ at strength $\psi_0=4\kappa_s$, the potential is
\begin{equation}
\psi_{\mathrm{NFW}}(x;\psi_0) = \frac{\psi_0}{2}
\begin{cases}
\ln^2\frac{x}{2} - \operatorname{arccosh}^2\frac{1}{x}, & 0 < x < 1, \\
\ln^2 2, & x = 1, \\
\ln^2\frac{x}{2} + \arccos^2\frac{1}{x}, & x > 1.
\end{cases}
\label{eq:nfw_pot}
\end{equation}
Factoring $\alpha_{\rm NFW}(x;\psi_0)=\psi_0 a_{\rm N}(x)$ with $a_{\rm N}(x)=\partial_x\psi_{\rm NFW}(x;1)$ removes $\psi_0$ from the critical condition and parameterizes the fold curve by $x_r$,
\begin{equation}
\psi_0(x_r)=\frac{1}{a_{\mathrm{N}}'(x_r)},\qquad
y_c(x_r)=\frac{a_{\mathrm{N}}(x_r)}{a_{\mathrm{N}}'(x_r)}-x_r.
\label{eq:nfw_fold_param}
\end{equation}
Equations~\eqref{eq:yc_cis} and~\eqref{eq:nfw_fold_param} locate image boundaries independently of any frequency grid. Near either radial fold, the merging pair obeys the local Airy scaling~\cite{Berry1980,Takahashi2003,Ezquiaga2025}
\begin{align}
|F_{\mathrm{caust}}(w, y)| &\propto w^{1/6} |\operatorname{Ai}(-\zeta_{\mathrm{Ai}})|, \nonumber\\
\zeta_{\mathrm{Ai}} &= \left(\frac{2}{|\psi'''(x_r)|}\right)^{1/3} w^{2/3}(y_c - y).
\label{eq:airy}
\end{align}
Because the transition width scales as $\Delta y\propto w^{-2/3}$, a diffracted signal from the vanished pair survives on the shadow side. The geometric delays and fold scales therefore organize the rapid phase structure that a neural representation should avoid relearning from scratch.

\subsection{SWELL}
\label{sec:architecture}

\begin{table}[!b]
\caption{Pointwise relative errors in $F$ and absolute phase residuals on the native frequency grids. The phase statistics cover the full band. The high-frequency column restricts the sample to $w\ge100$.}
\label{tab:spectra}
\centering\footnotesize
\setlength{\tabcolsep}{2.5pt}
\renewcommand{\arraystretch}{1.15}
\begin{ruledtabular}
\begin{tabular}{lrrrr}
 & \multicolumn{2}{c}{Full-band $e_F$ (\%)} & $e_F$ (\%), $w\ge100$ & $|\Delta\phi|$ (mrad)\\
\cline{2-3}
Lens & Median & P95 & P95 & P95\\
\hline
PM & 1.05 & 3.88 & 5.36 & 28.1\\
SIS & 0.904 & 4.04 & 4.80 & 29.1\\
TSIS & 0.437 & 3.56 & 4.10 & 15.6\\
CIS & 0.0439 & 0.317 & 0.853 & 1.28\\
NFW & 0.0168 & 0.0588 & 0.0594 & 0.383\\
\end{tabular}
\end{ruledtabular}
\end{table}

\paragraph{Carrier--envelope decomposition.}
On a logarithmic frequency grid $u=\log_{10}w$, the phase of a geometric fringe varies at rate $|\partial_u(w\Delta T)|=(\ln 10)w|\Delta T|$. Stationarity of the Fermat surface likewise gives $|\partial_y(w\Delta T)|=w|\bm x_1-\bm x_0|$ for a collinear pair. Standard neural networks exhibit spectral bias toward low frequencies~\cite{Rahaman2019}, making both gradients expensive to resolve directly. Referencing phases to the earliest arrival isolates the rapid oscillation inside an explicit carrier,
\begin{equation}
F(w,\bm{\lambda}) = \mathcal{A}_0(w,\bm{\lambda}) + \mathcal{A}_1(w,\bm{\lambda}) e^{i w \Delta T(\bm{\lambda})}.
\label{eq:carrier_env}
\end{equation}
In the isolated stationary-point regime, each term reduces to $|\mu_j|^{1/2}e^{-i\pi m_j/2}+\mathcal O(w^{-1})$~\cite{Takahashi2004}. Here Eq.~\eqref{eq:carrier_env} motivates the parameterization while training supervises only the total field $F$, leaving individual learned coefficients nonunique.

\paragraph{Geometric encoding and adaptive sinusoidal backbone.}
Geometric quantities enter both the encoder inputs and the readout [Fig.~\ref{fig:arch}(a)]. For each profile $p$, a map $\mathbf x_p=\Phi_p(w,\bm\lambda)$ feeds a separately trained network $N_{\theta,p}$, and a readout $D_p$ reconstructs the amplification factor,
\begin{equation}
\mathbf c_p=N_{\theta,p}(\mathbf x_p),\qquad
F_{\theta,p}=D_p(\mathbf c_p;\Phi_p).
\label{eq:pipeline}
\end{equation}
Table~\ref{tab:profiles} lists the inputs and readouts across all five profiles. For PM, $\sin(w\Delta T_{\rm PM})$ and $\cos(w\Delta T_{\rm PM})$ track fringe phase continuously across wraps into a polar amplitude--phase readout. For profiles with an internal scale, radial rescaling introduces combinations such as $wx_b$ and $wx_c$.

\begin{figure*}[t]
\centering
\includegraphics[width=\textwidth]{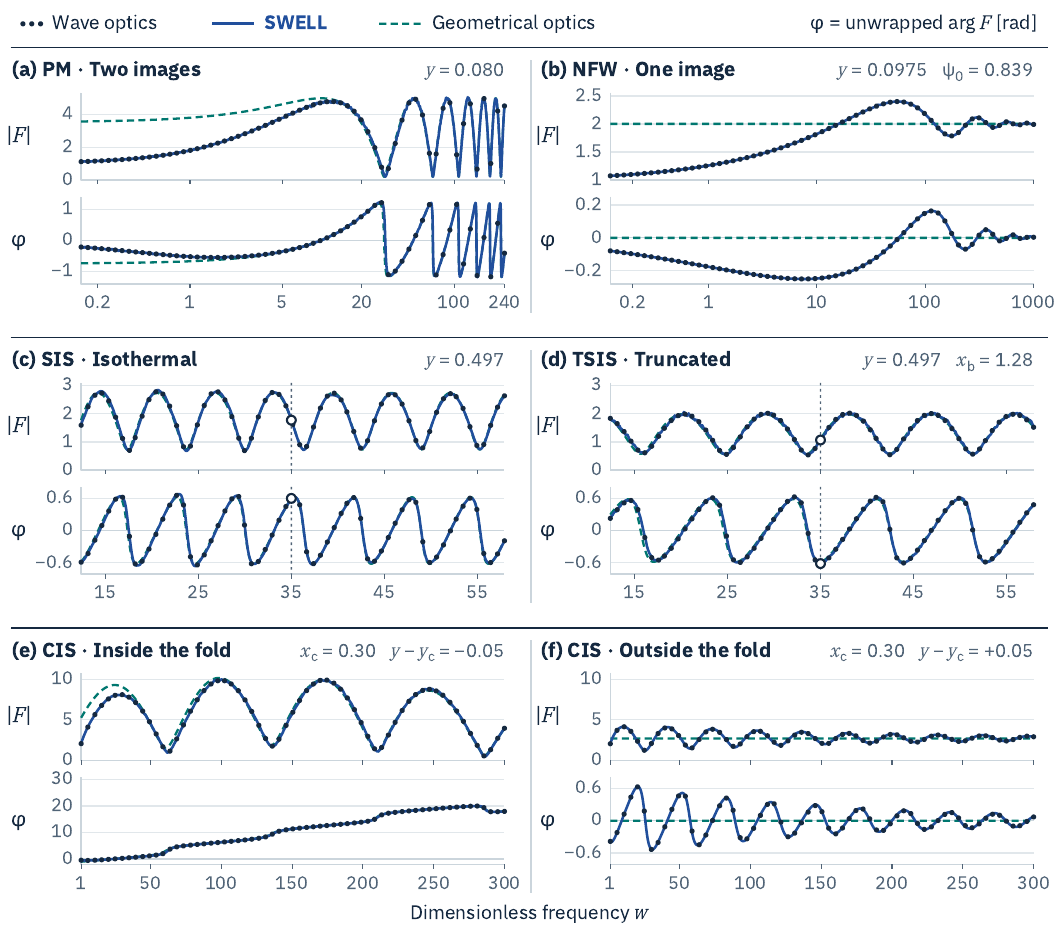}
\caption{Amplitude and unwrapped phase relative to the earliest arrival. Dots denote wave optics, solid curves \textsc{SWELL}, and dashed curves geometrical optics. (a,b) PM fringes persist while single-image NFW oscillations decay. (c,d) At fixed $y$, truncation widens the fringes. Open circles mark $w=35$. (e,f) The CIS sources lie equally far inside and outside the fold. Phase scales vary across panels.}
\label{fig:spectra}
\end{figure*}

For PM, SIS, TSIS, and CIS, the encoder adapts sinusoidal layers~\cite{Sitzmann2020,Liu2023finer} with a trainable channel scale $\bm s_\ell$ initialized to unity,
\begin{equation}
\bm h_\ell=\sin\!\left[\omega_\ell\bm s_\ell\odot
(\bm W_\ell\bm h_{\ell-1}+\bm b_\ell)\right],
\label{eq:channel_sine}
\end{equation}
where $\bm h_0=\mathbf x_p$ and the layer factor $\omega_\ell$ remains fixed. Optimizing $\bm s_\ell$ jointly with weights and biases adjusts each channel's effective frequency response independently. NFW relies on fixed scaling without a separate learned $\bm s_\ell$.

\paragraph{Coherent reconstruction across caustics.}
For SIS, a smooth gate blends a Cartesian baseline $D$ with the two-image carrier $e^{2iyw}$ as the saddle approaches the origin. TSIS applies a gate directly to the truncated-potential saddle term, absorbing its constant Morse factor into the learned coefficient so the readout reduces to a single field across the pseudo-caustic.

Inside the CIS radial caustic [Fig.~\ref{fig:arch}(b)], six real outputs of a single linear projection form three complex coefficients sharing the encoder representation. Including the saddle and maximum Morse factors gives
\begin{equation}
F_\theta = A_0 + g_c \left( -i A_s e^{i w \Delta T_s} - A_m e^{i w \Delta T_m} \right),
\label{eq:readout_cis}
\end{equation}
where $\Delta T_s$ and $\Delta T_m$ are the secondary delays relative to the minimum. Near the fold, the CIS encoder receives the bounded Airy coordinate
\begin{equation}
\zeta=S_5(y_c/\delta_b)\tanh\zeta_{\rm Ai},
\label{eq:zeta_cis}
\end{equation}
built from $\zeta_{\rm Ai}$ in Eq.~\eqref{eq:airy} and the smooth step $S_5(t)=z^3(10-15z+6z^2)$ with $z=\min(1,\max(0,t))$. The gate $g_c=S_5[(y_c-y)/d]S_5(y_c/\delta_b)$ uses $d=\max(\delta_b,0.15y_c)$ and $\delta_b=0.008$. As $y\to y_c^-$, the gate closes and Eq.~\eqref{eq:readout_cis} reduces to $A_0$, which alone represents the diffracted field on the shadow side [Fig.~\ref{fig:arch}(d)]; when no fold exists ($x_c\ge 1/2$), both $\zeta$ and $g_c$ vanish identically.

NFW takes the alternative path across its radial fold. Both secondary delays continue beyond $y_c$ via the Fermat delay at the negative critical point $-x_r$, contributing $(A_s+A_m)e^{iwT(-x_r,y)}$ inside a common envelope even though no secondary geometric images remain. Near the optical axis, a prefactor based on the positive image radius $x_+$ scales the total field:
\begin{equation}
B=\sqrt{1+\min(wx_+^2,x_+/y)}.
\label{eq:prefactor}
\end{equation}
At fixed $w$, the term $wx_+^2$ bounds the growth as $y\to 0$, whereas $x_+/y$ restores the geometric magnification scaling away from alignment. Factoring out $B$ leaves the network to represent the dimensionless complex modulation.

\begin{figure*}[t]
\centering
\includegraphics[width=\textwidth]{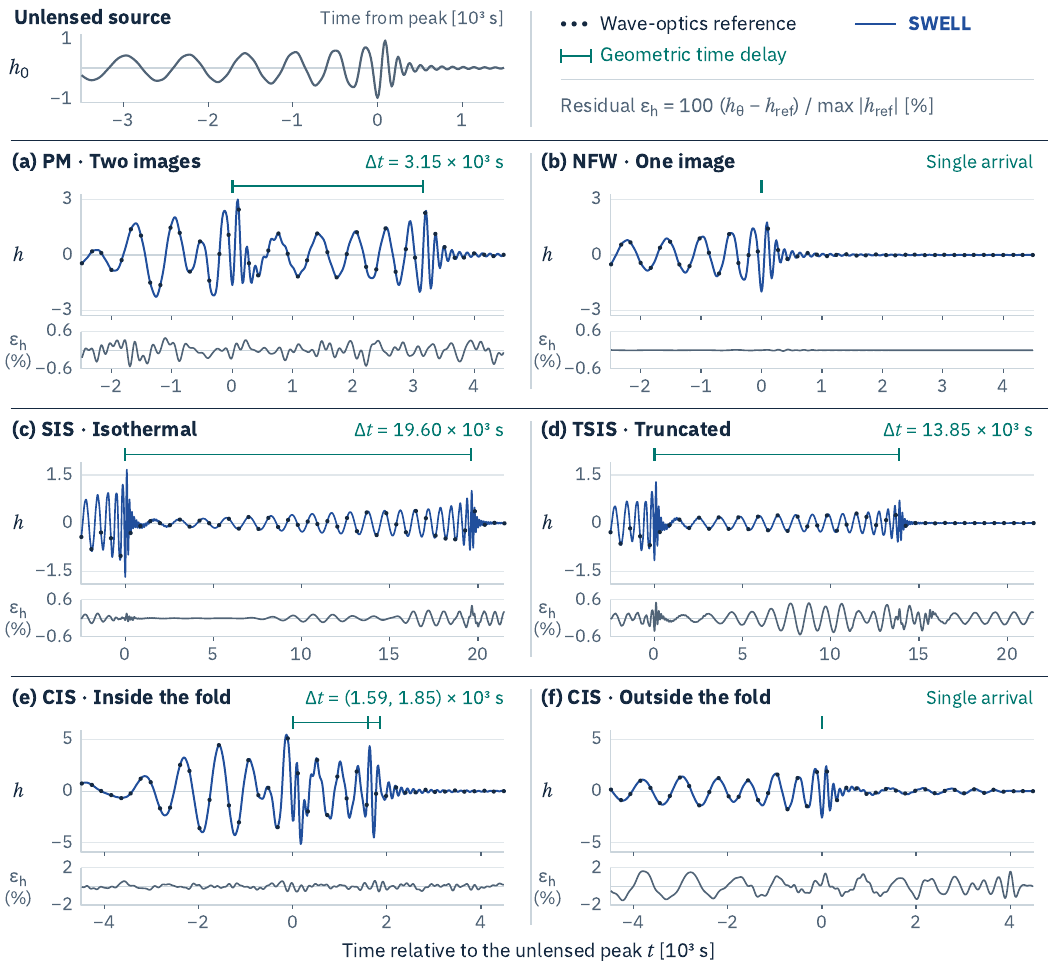}
\caption{Time-domain strains for the six configurations of Fig.~\ref{fig:spectra} at $\mathcal R_M=500$, normalized and aligned to the peak absolute unlensed strain. Teal ticks mark geometric arrivals. (a,b) A delayed chirp appears for PM but not for the single-image NFW halo. (c,d) Outer truncation shortens the delay between isothermal chirps. (e,f) Weak oscillations survive past the CIS fold; this pair is excluded from waveform test statistics. Lower traces plot unaligned residuals as percentages of each reference peak ($\pm0.6\%$ in (a)--(d), $\pm2\%$ in (e,f)). Only displayed waveforms apply a band-edge taper.}
\label{fig:timedomain}
\end{figure*}

\begin{figure*}[t]
\centering
\includegraphics[width=\textwidth]{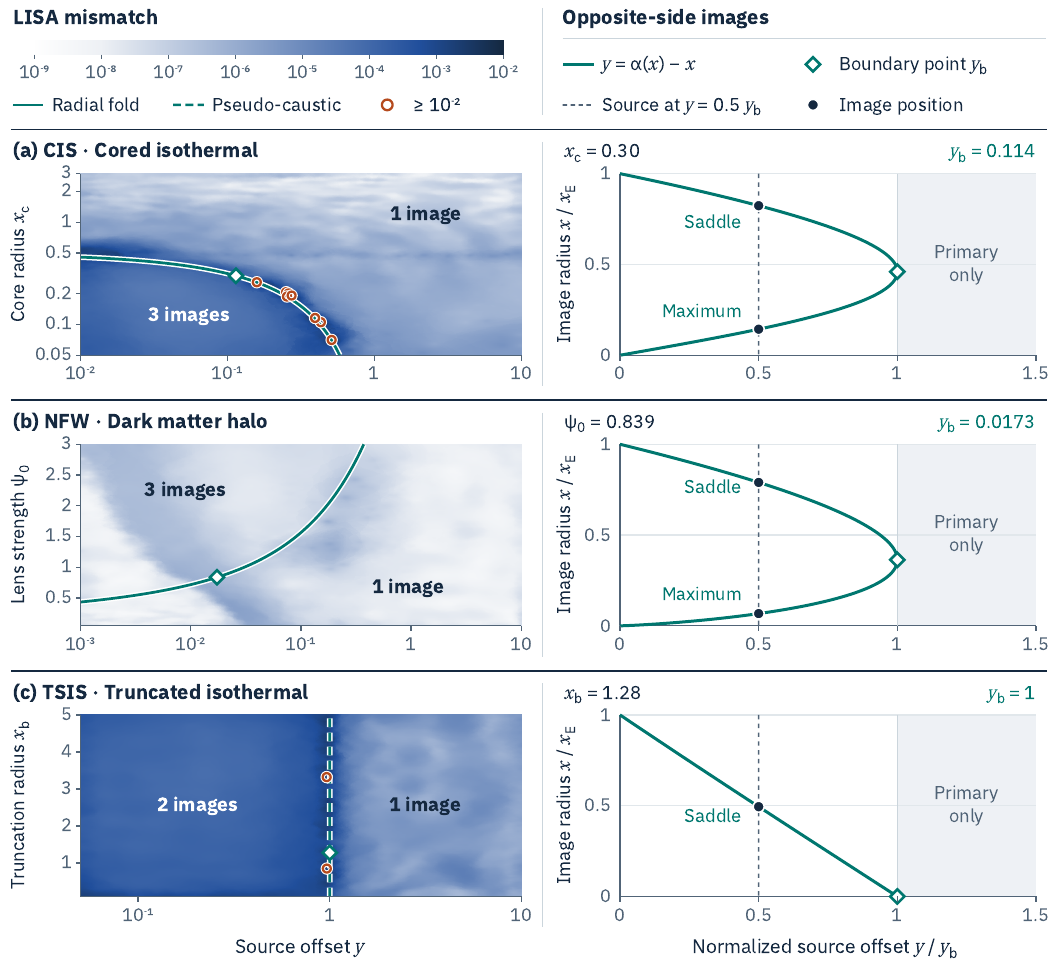}
\caption{LISA mismatch and image multiplicity at $\mathcal R_M=500$. Labels count geometric images. Orange circles mark $\mathcal M_{\rm LISA}\ge10^{-2}$ and overlap in (a). Diamonds connect each boundary $y_b$ to the opposite-side image branches at right. Dots locate images at $y=y_b/2$. The saddle and maximum merge at the radial fold for (a) CIS and (b) NFW. For (c) TSIS the saddle reaches the origin at the pseudo-caustic.}
\label{fig:heatmaps}
\end{figure*}

\subsection{Wave-optics data and training}
\label{sec:data}

\paragraph{Reference spectra and numerical verification.}
Because the amplification factor is independent of the binary waveform, reference targets $F_{\rm ref}(w,\bm\lambda)$ require sampling only lens parameters and frequencies. Point-mass targets follow the analytic hypergeometric solution~\cite{Takahashi2003}. For CIS and TSIS, waveform references employ direct integration at the highest lens mass and interpolation at lower masses, while each spectrum mixes logarithmic and uniform frequency spacing so that $\Delta w|\Delta T|<\pi$ resolves high-frequency fringes. For NFW, an independent integral exposed a small-offset ($y<0.01$) bias in the original tabulation; the revised spectra evaluate Eq.~\eqref{eq:hankel} on a deformed contour and are checked against a real-axis integral with a rotated tail.

Cross-checks between independent reference calculations use the regularized metric $|\delta F|/\max(1,|F|)$, which stays bounded at destructive-interference minima. High-precision PM evaluations and refined SIS quadratures agree below $10^{-6}$. For NFW, the two integration contours agree within $4.51\times10^{-7}$ across all $5000$ test geometries.

\paragraph{Disjoint splits and evaluation cohorts.}
Training, validation, and waveform tests use disjoint lens geometries. Table~\ref{tab:specs} gives the training domains and sample sizes for each profile, with PM counts taken from the final stage. NFW geometries follow a Sobol sequence. The waveform tests reuse the same $5000$ held-out geometries per profile at each mass ratio, so changes with lens mass can be measured at fixed geometry.

Table~\ref{tab:spectra} uses PM and SIS development spectra and native validation spectra for TSIS and CIS. The separate CIS spectral test set is excluded. The native grids span the frequency ranges in Table~\ref{tab:specs}. For NFW, spectral tests use the waveform-test geometries at $2000$ logarithmically spaced frequencies.

\paragraph{Precision, objectives, and optimization.}
Because a delay error $\delta T$ creates a phase error $w\,\delta T$, image positions, delays, and carrier phases are evaluated in double precision before the network runs in single precision. Near interference minima the phase winds rapidly, so PM, TSIS, and CIS minimize
\begin{equation}
\ell = (\hat{a} - a)^2 + 2 q(|F|) \|\hat{\bm{v}} - \bm{v}\|^2,
\label{eq:loss}
\end{equation}
where $a=\log_{10}|F|$ and $\bm v$ is the unit phase vector of $F$. PM and TSIS set $q=1$, while CIS uses $q=|F|^2/(|F|^2+\sigma_q^2)$ with $\sigma_q^2=0.25$ to downweight phase noise at minima. SIS and NFW optimize complex residuals; the NFW per-frequency loss is
\begin{equation}
\ell_{\rm NFW}=\frac{|F_\theta-F|}{\sqrt{|F|^2+\sigma_q^2}},
\label{eq:nfw_loss}
\end{equation}
with the same $\sigma_q^2=0.25$. All networks train with Adam under cosine or plateau learning-rate schedules. PM and SIS select checkpoints by validation spectral error, TSIS by native validation loss, CIS at the endpoint of its refined-spectrum training, and NFW by a weighted validation quantile of each geometry's squared relative $L_2$ error.

\subsection{Waveform construction and evaluation metrics}
\label{sec:implementation}

\paragraph{Spectral errors.}
Pointwise accuracy on each profile's native frequency grid is quantified by the relative complex error and principal phase residual,
\begin{align}
e_F(w,\bm{\lambda}) &= \frac{|F_\theta(w,\bm{\lambda}) - F_{\mathrm{ref}}(w,\bm{\lambda})|}{|F_{\mathrm{ref}}(w,\bm{\lambda})|}, \nonumber\\
\Delta\phi(w,\bm{\lambda}) &= \arg\!\left[F_\theta(w,\bm{\lambda}) F_{\mathrm{ref}}^*(w,\bm{\lambda})\right].
\label{eq:ef_dphi}
\end{align}
A fixed absolute error inflates $e_F$ inside a deep interference minimum where the signal power is small. Table~\ref{tab:spectra} pools frequency--geometry pairs per profile and reports $e_F$ both over the full band and for $w\ge100$.

\paragraph{Physical waveforms and detector weighting.}
Waveform tests adopt an equal-mass, nonspinning binary black hole with detector-frame total mass $M_{\rm tot}=2\times10^6\,M_\odot$ at a luminosity distance $D_{\rm lum}=10\,\mathrm{Gpc}$, modeled with \textsc{IMRPhenomD}~\cite{Husa2016,Khan2016}. The lens mass scale maps physical frequency $f$ to dimensionless frequency via $w=8\pi G M_{L,z}f/c^3$. We define $\mathcal R_M\equiv M_{L,z}/M_{\rm tot}$ as the redshifted lens-mass-to-binary-total-mass ratio. The component mass ratio is fixed at $q=m_2/m_1=1$, while the mass-scaling experiments vary $\mathcal R_M$ and shift the sampled $w$ interval at fixed binary spectrum. Under the Fourier convention $e^{-2\pi i f t}$, positive delays in Eq.~\eqref{eq:fgo} require complex conjugation,
\begin{equation}
\tilde{h}_L(f) = F^*(w(f), \bm{\lambda})\, \tilde{h}_0(f),
\label{eq:conjugate}
\end{equation}
ensuring delayed images arrive after the earliest chirp in the inverse transform.

The detector band spans $0.100$ to $8.078\,\mathrm{mHz}$ on $7979$ frequencies spaced by $1\,\mu\mathrm{Hz}$. Using unit weighting or the sky-averaged instrumental noise $S_n(f)$ of LISA and Taiji~\cite{Robson2019,Liu2023}, the noise-weighted inner product is
\begin{equation}
\langle a,b\rangle=4\,\mathrm{Re}\int df\,\frac{\tilde a(f)\tilde b^*(f)}{S_n(f)}.
\end{equation}
At a relative time shift $\Delta t$, the phase-maximized, noise-weighted overlap is
\begin{equation}
\mathcal{O}(\Delta t)=
\frac{4\left|\displaystyle\int_{f_{\min}}^{f_{\max}}
\frac{\tilde h_{\rm ref}(f)\tilde h_{\theta}^{*}(f)}{S_n(f)}
 e^{2\pi i f\Delta t}\,df\right|}
{\left[\langle h_{\rm ref},h_{\rm ref}\rangle
\langle h_{\theta},h_{\theta}\rangle\right]^{1/2}},
\label{eq:overlap}
\end{equation}
where the modulus maximizes over a constant relative phase. We then define
\begin{equation}
\mathcal{O}_{\max}=\max_{\Delta t}\mathcal{O}(\Delta t),
\qquad
\mathcal{M}=1-\mathcal{O}_{\max}.
\label{eq:mismatch}
\end{equation}
The maximization over $\Delta t$ is evaluated with a zero-padded $65\,536$-point FFT on the discrete frequency grid.

Each frequency contributes to the reference squared norm in proportion to
\begin{equation}
\mathcal{W}(f) \propto \frac{|\tilde{h}_0(f)|^2 |F_{\mathrm{ref}}(w(f),\bm{\lambda})|^2}{S_n(f)}.
\label{eq:weight}
\end{equation}
Each GO comparison uses the same lens geometries, detector weights, and alignment as \textsc{SWELL}. For visualization alone, Fig.~\ref{fig:heatmaps} averages $\log_{10}\mathcal M_{\rm LISA}$ over the 12 nearest test points with distance weights. All percentiles use unsmoothed values.

\begin{figure*}[t]
\centering
\includegraphics[width=\textwidth]{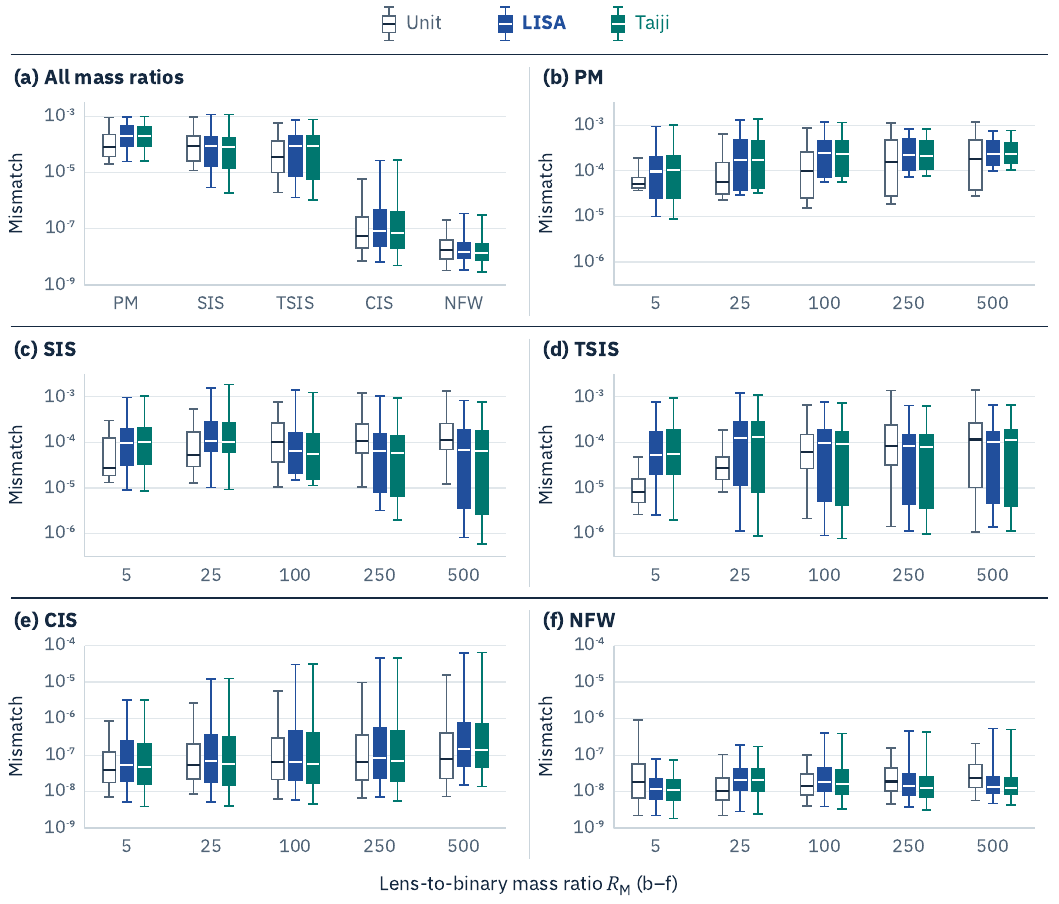}
\caption{Waveform mismatch under unit, LISA, and Taiji weighting, from left to right within each group. (a) Each lens profile pools the five mass ratios with equal weight. (b)--(f) Each profile uses the same geometries across mass ratios. Boxes enclose the interquartile range, lines mark medians, and whiskers span the 5th to 95th percentiles. Panel (a) has its own vertical scale. Panels (b)--(d) share one scale and (e,f) another.}
\label{fig:massscan}
\end{figure*}

\begin{table*}[t]
\caption{LISA mismatch at $\mathcal R_M=500$ for the fiducial binary. The ratio compares the two 95th percentiles within each sample. Values above unity favor \textsc{SWELL}. The paired 95\% bootstrap interval for the CIS near-fold ratio is $[1.40,50.4]$. Dashes indicate unavailable GO results.}
\label{tab:waveforms}
\centering\small
\setlength{\tabcolsep}{10pt}
\renewcommand{\arraystretch}{1.13}
\begin{ruledtabular}
\begin{tabular}{llrrr}
 & & \multicolumn{2}{c}{LISA mismatch P95} & P95 ratio\\
\cline{3-4}
Lens & Sample & \textsc{SWELL} & GO & GO/\textsc{SWELL}\\
\hline
PM & All & $7.45\times10^{-4}$ & $3.11\times10^{-4}$ & 0.418\\
SIS & All & $8.35\times10^{-4}$ & $3.64\times10^{-4}$ & 0.435\\
TSIS & All & $6.61\times10^{-4}$ & --- & ---\\
\hline
CIS & All & $6.36\times10^{-5}$ & $2.76\times10^{-4}$ & 4.34\\
 & Multiple images & $5.83\times10^{-4}$ & $2.94\times10^{-3}$ & 5.04\\
 & Near fold & $2.15\times10^{-2}$ & $1.87\times10^{-1}$ & 8.68\\
\hline
NFW & All & $5.35\times10^{-7}$ & $1.09\times10^{-2}$ & $2.04\times10^4$\\
 & Multiple images & $5.06\times10^{-7}$ & $2.44\times10^{-2}$ & $4.82\times10^4$\\
\end{tabular}
\end{ruledtabular}
\end{table*}

\section{Results}
\label{sec:results}

\subsection{Reconstruction of wave-optics amplification factors}
\label{sec:spectra}

\paragraph{Role of geometric phase information.}
Because the PM readout outputs amplitude and phase directly, PM isolates the value of supplying geometric phases at the input. Appending $(\sin w\Delta T_{\rm PM},\cos w\Delta T_{\rm PM})$ cuts the 95th-percentile (P95) validation error at $4500$ training steps from $87.8\%$ to $11.6\%$ for $w\ge100$ and from $41.4\%$ to $7.77\%$ across the full grid, holding hidden layers, split, and optimizer fixed. At the output, dropping the CIS saddle term in Eq.~\eqref{eq:readout_cis} at fixed learned coefficients reduces fringe contrast while leaving interference between the remaining two terms [Fig.~\ref{fig:arch}(c)]. Evaluating exact geometric carriers directly at each target frequency also avoids the Nyquist aliasing that arises when interpolating tabulated spectra~\cite{Wright2022} across logarithmic grids where $(w_{k+1}-w_k)|\Delta T|>\pi$.

\paragraph{Spectral morphology and error hierarchy.}
Figure~\ref{fig:spectra} shows how image topology shapes $F(w)$. Two persistent PM images sustain high-frequency fringes [Fig.~\ref{fig:spectra}(a)], whereas single-image NFW rises through a broad diffraction peak toward its geometric limit [Fig.~\ref{fig:spectra}(b)]. At equal offset, TSIS truncation widens fringe spacing relative to SIS and inverts the phase at $w=35$ [Fig.~\ref{fig:spectra}(c,d)]. Across the CIS fold at $x_c=0.30$, phase winds inside the caustic, yet weak oscillations persist outside where GO stays flat [Fig.~\ref{fig:spectra}(e,f)]; $A_0$ reproduces those residual oscillations alone.

Table~\ref{tab:spectra} summarizes native-grid spectral accuracy in two tiers: full-band $e_F$ P95 lies between $3.56\%$ and $4.04\%$ for PM, SIS, and TSIS, dropping to $0.317\%$ for CIS and $0.0588\%$ for NFW. For $w\ge100$, P95 reaches $0.853\%$ for CIS and stays near $0.06\%$ for NFW. Because $e_F$ divides by $|F_{\rm ref}|$, deep minima dominate pointwise tails despite low weight in Eq.~\eqref{eq:weight}.

\subsection{Generation of lensed gravitational waveforms}
\label{sec:waveforms}

\paragraph{Time-domain waveforms.}
The same six configurations appear in the time domain at $\mathcal R_M=500$ in Fig.~\ref{fig:timedomain}. Linear phase slopes in frequency map to arrival-time differences
\begin{equation}
\Delta t=\frac{4GM_{L,z}}{c^3}|\Delta T|,
\label{eq:arrival}
\end{equation}
so isolated pairs produce frequency fringes spaced by $1/\Delta t$. The delayed PM chirp vanishes for single-image NFW [Fig.~\ref{fig:timedomain}(a,b)], while TSIS pulls the secondary chirp from $19.60\times10^3\,\mathrm{s}$ (SIS) forward to $13.85\times10^3\,\mathrm{s}$ [Fig.~\ref{fig:timedomain}(c,d)]. Inside the CIS fold, two delayed chirps separated by $260\,\mathrm{s}$ overlap directly [Fig.~\ref{fig:timedomain}(e)]; outside, the damped spectral fringes become weak trailing oscillations [Fig.~\ref{fig:timedomain}(f)], with window peak residuals of $0.61\%$ and $1.64\%$, respectively.

\paragraph{Image topology, tails, and reference accuracy.}
Mapping $\mathcal M_{\rm LISA}$ onto parameter space ties the error tails directly to image boundaries [Fig.~\ref{fig:heatmaps}]. Across full held-out samples at $\mathcal R_M=500$, the P95 mismatch spans $5.35\times10^{-7}$ for NFW to $8.35\times10^{-4}$ for SIS [Table~\ref{tab:waveforms}]. For a distinguishability threshold $D=10$, the illustrative signal-to-noise scale $\rho_\star=\sqrt{D/(2\mathcal M)}$~\cite{Lindblom2008,Flanagan1998,Purrer2020} ranges from roughly $77$ to $3060$.

Radial folds separate the CIS and NFW tails. For CIS, the P95 mismatch climbs from $6.36\times10^{-5}$ overall to $0.0215$ for the $116$ configurations with $|y-y_c|\le0.05$ and $0<x_c<1/2$. All eight cases exceeding $0.01$ sit on the shadow side [Fig.~\ref{fig:heatmaps}(a)] where $A_0$ alone represents the diffracted field. Refining the CIS training spectra lowers this near-fold P95 by factors of $6.2$ to $7.4$ across three seeds, though the paired 95\% bootstrap interval for the difference spans zero in the third seed. By contrast, NFW continues both secondary phases beyond its fold; its worst mismatch over the full sample is $2.32\times10^{-6}$, and near alignment ($y<0.01$) the contour-trained model achieves a P95 of $4.00\times10^{-7}$.

Central cusps govern the remaining outliers. For TSIS, both cases above $0.01$ lie just inside the pseudo-caustic at $y=0.964$ and $0.966$ [Fig.~\ref{fig:heatmaps}(c)]. Demodulating the carrier before interpolating logarithmic spectra proves essential here: relative to direct integration on the same geometries, direct complex interpolation yields a LISA P95 of $0.172$, whereas carrier-demodulated interpolation drops it to $3.09\times10^{-5}$. For SIS, errors concentrate near the optical axis, where the carrier is inactive for $y<0.005$ and $18$ of $35$ geometries exceed $\mathcal M_{\rm LISA}=0.01$.

\begin{figure*}[t]
\centering
\includegraphics[width=\textwidth]{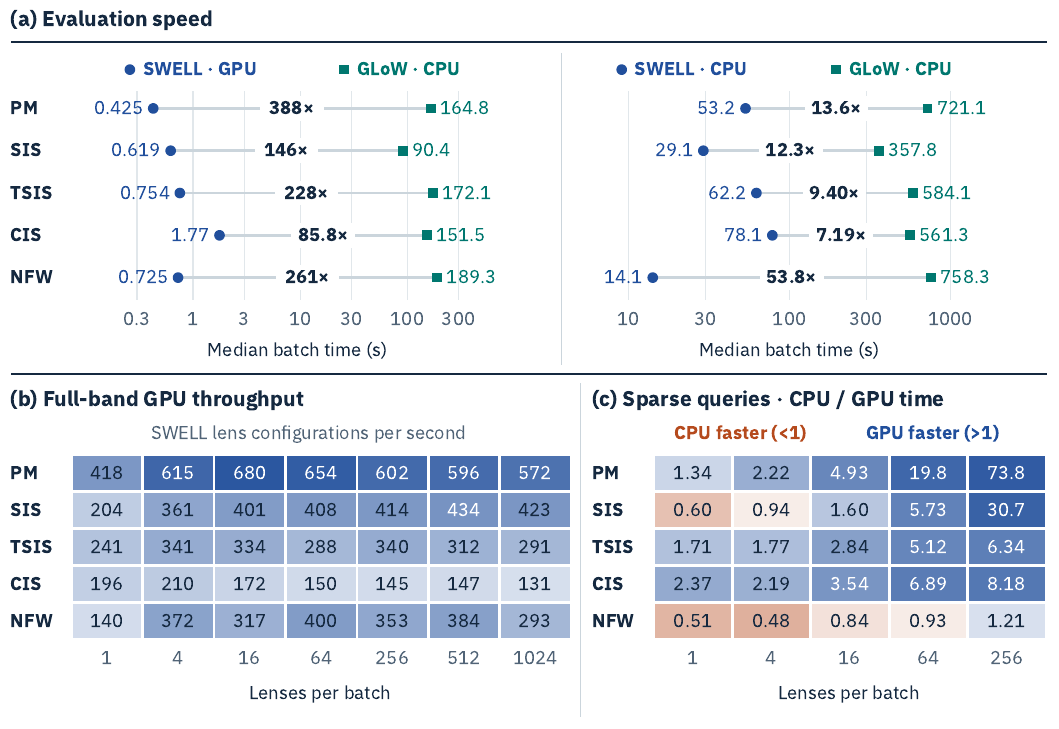}
\caption{Evaluation of $F$ on dual Xeon Platinum 8336C CPUs and one RTX 4090. (a) Median batch times for $256$ lenses at $7979$ frequencies each. The GPU and single-thread CPU comparisons use four and one \textsc{GLoW} workers, respectively. (b) Full-band GPU throughput in lens configurations per second. (c) At $32$ frequencies per lens, orange favors the CPU and blue the GPU.}
\label{fig:runtime}
\end{figure*}

\paragraph{Comparison with geometrical optics.}
At $\mathcal R_M=500$, geometrical optics gives smaller mismatches for most single-image CIS and NFW configurations. Close to a fold the delay between merging images vanishes, and the separate stationary-phase contributions cease to resolve the wave field. In the CIS near-fold sample the P95 mismatch falls from $0.187$ with GO to $0.0215$ with \textsc{SWELL} [Table~\ref{tab:waveforms}]. For multiple-image NFW halos it falls from $2.44\times10^{-2}$ to $5.06\times10^{-7}$. These tails explain how GO can be more accurate for most configurations yet have a larger full-sample P95 for both profiles.

\subsection{Lens-mass scaling and detector dependence}
\label{sec:mass_scaling}

\paragraph{Spectral weighting across the inspiral band.}
Raising $M_{L,z}$ at fixed binary mass shifts every fixed-$w$ fringe to lower detector frequency, transferring error weight across the sensitivity curve. Across $\mathcal R_M=5$ to $500$, the observing band moves from $0.124\lesssim w\le10$ into $12.4\lesssim w\le1000$ at fixed weights and geometries [Fig.~\ref{fig:massscan}], with only the lowest NFW frequency node dipping fractionally below its training bound. Where acceleration noise dominates the inspiral band, $S_n\propto f^{-4}$ and $|\tilde h_0|^2\propto f^{-7/3}$ combine in Eq.~\eqref{eq:weight} to give $\mathcal W\propto f^{5/3}|F_{\rm ref}|^2$. For the point lens of Fig.~\ref{fig:timedomain}(a) at $\mathcal R_M=500$, frequencies above $w=100$ carry only $3.6\%$ of the squared norm under unit weighting, versus $98.8\%$ for LISA and $99.4\%$ for Taiji.

\paragraph{Contrasting mass-ratio trends and GO crossover.}
That spectral tilt reverses the scaling of PM upper whiskers between $\mathcal R_M=25$ and $500$: the P95 nearly doubles under unit weighting yet drops by roughly $40\%$ for both LISA and Taiji [Fig.~\ref{fig:massscan}(b)]. LISA P95 likewise peaks at $\mathcal R_M=25$ for SIS and TSIS, whereas it rises monotonically for CIS and NFW while their medians shift little, with NFW staying near $10^{-8}$ even as its P95 grows nearly sevenfold. Against matched GO baselines available for PM and SIS across all five ratios, \textsc{SWELL} achieves a $22.3\times$ lower P95 mismatch at $\mathcal R_M=5$ for both profiles. As diffraction subsides at higher mass ratios, GO first attains a lower full-sample P95 at $\mathcal R_M=250$ for SIS and $500$ for PM.

\subsection{Computational performance}
\label{sec:performance}

\paragraph{Full-band batch throughput.}
For $N_\lambda=256$ distinct lenses across $7979$ frequencies, GPU evaluation runs $85.8\times$ to $388\times$ faster than four \textsc{GLoW} workers, and single-thread CPU evaluation runs $7.19\times$ to $53.8\times$ faster than one worker [Fig.~\ref{fig:runtime}(a)]. Timings include \textsc{GLoW} initialization and \textsc{SWELL} root finding, feature construction, evaluation, summation, and GPU transfers with weights in memory. Throughput saturates past moderate batches, peaking for PM at $N_\lambda=16$ and CIS at $N_\lambda=4$ [Fig.~\ref{fig:runtime}(b)].

\paragraph{Sparse-frequency crossover.}
Relative binning~\cite{Zackay2018} evaluates far fewer frequencies, shifting the balance toward launch overhead. At $32$ frequencies per lens [Fig.~\ref{fig:runtime}(c)], the GPU beats one CPU thread at every tested batch for PM, TSIS, and CIS. For SIS and NFW, CPU wins for single configurations, with GPU overtaking by $N_\lambda=16$ (SIS) and $N_\lambda=256$ (NFW).

\section{Discussion}
\label{sec:discussion}

Relative image delays govern frequency-domain fringes, time-domain chirp separations, and grid sampling. Comparing SIS and TSIS at fixed offset shows how truncation shifts fringe spacing and secondary arrival time while fixing the pseudo-caustic. Evaluating exact Fermat phases at target frequencies preserves this alignment across mass ratios without inflating lookup tables. Because learned coefficients are constrained only by their sum, physical interpretation rests on this phase structure instead of isolated amplitudes.

Caustic crossing differs fundamentally from high-frequency fringe tracking. Where the delay vanishes at a radial fold, CIS gates off both secondary terms and relies on $A_0$ on the shadow side, where its largest mismatches cluster. NFW retains a continued secondary phase anchored at $-x_r$ with much smaller tails. Because the two profiles also differ in domain geometry, sampling, and reference integration, isolating the benefit of phase continuation requires testing both readouts on identical CIS geometries.

For PM and SIS at $\mathcal R_M=5$, \textsc{SWELL} reduces the P95 mismatch by a factor of $22.3$ relative to GO. At $\mathcal R_M=500$, GO is more accurate by this measure for both profiles. The strong high-frequency weighting of LISA and Taiji favors GO when images are well separated. Near a fold, even a high observing frequency can leave the phase difference between two images small.

External shear breaks the axial symmetry required by Eq.~\eqref{eq:hankel}. Stationary delays still supply the phases, but a more general surrogate must track the changing image branches and the diffracted field beyond each caustic. The timings here cover only $F$, which can be reused across binaries. Detector-weighted mismatches depend on the source spectrum through Eq.~\eqref{eq:weight}.

\begin{acknowledgments}
We thank the Taiji Data Challenge team for the Triangle simulator. This work was supported by the National Key R\&D Program of China under Grant No. 2025YFE0217300 and the International Partnership Program of the Chinese Academy of Sciences (Grant No. 025GJHZ2023106GC).
\end{acknowledgments}

\end{document}